\documentclass[aps,prb,preprint,superscriptaddress]{revtex4-2}
\usepackage{graphicx}
\usepackage{amsmath}

\usepackage{booktabs}
\newcommand{\figwidth}{\columnwidth}
\begin{document}

\title{Temperature-dependent phonons and the Gr\"uneisen parameter of tantalum}

\author{Bimal K.C.}
\email[]{bkc@miners.utep.edu}
\affiliation{Physics Department, University of Texas at El Paso, El Paso, Texas 79968}
\author{Jorge A. Mu\~noz}
\email[]{jamunoz@utep.edu}
\affiliation{Physics Department, University of Texas at El Paso, El Paso, Texas 79968}
\author{R. Ravelo}
\email[]{rravelo@utep.edu}
\affiliation{Physics Department, University of Texas at El Paso, El Paso, Texas 79968}
\affiliation{Theoretical Division, Los Alamos National Laboratory, Los Alamos, New Mexico 87545}

\date{December 30, 2026}

\begin{abstract}
  In the widely used quasiharmonic approximation (QHA), phonon frequencies
depend on temperature only implicitly through thermal volume changes---an
assumption generally considered reliable well below melting. Using
body-centered-cubic (bcc) tantalum as a prototypical refractory metal,
we show that phonon anharmonicity is already significant at room
temperature, directly governing the Gr\"uneisen parameter. Extracting
temperature-dependent effective force constants from \textit{ab initio}
molecular dynamics at 300~K via harmonic ensemble lattice dynamics (HELD)
yields a vibrational Gr\"uneisen parameter (1.71) much closer to
experiment (1.64) and well below 0~K QHA predictions. Microscopically,
thermal renormalization causes the lower transverse acoustic branch
(TA2) near the N point to stiffen with increasing volume, generating
large negative mode Gr\"uneisen parameters that lower the average. These
results highlight the importance of anharmonic phonon renormalization
for finite-temperature modeling of bcc transition metals and for
accurately predicting the thermal properties and equation of state of
tantalum, even under ambient conditions.
\end{abstract}

\maketitle

\section{Introduction}

Tantalum occupies an important place in high-pressure,
high-temperature research. It is a prototypical body-centered-cubic
(bcc) metal with a high melting temperature, no experimentally
observed solid--solid phase transition and considerable ductility,
properties that have made it a standard material for pressure
calibration and gasketing in static-compression experiments and a
benchmark system for theories of metals under extreme conditions. Its
room-temperature equation of state (EOS) has been measured by x-ray
diffraction to above 270~GPa~\cite{dewaele2004equations,
  perreault2022strength}, the pressure derivatives of its elastic
moduli are known from ultrasonic
experiments~\cite{katahara1976pressure}, and its phonon dispersion
relations at ambient conditions were determined by inelastic neutron
scattering decades ago~\cite{woods1964lattice}. Tantalum likewise has
served as a testbed for first-principles thermal EOS and melting
studies~\cite{cohen2001thermal, taioli2007melting} and for large-scale
molecular-dynamics simulations of shock compression and
plasticity~\cite{ravelo2013shock}. In all of these applications, the
central quantity connecting the mechanical and thermal responses of
the metal is the Gr\"uneisen parameter.

The Gr\"uneisen parameter $\gamma$ measures the volume dependence of
the lattice vibrational spectrum and thereby controls the thermal
contribution to the pressure. Macroscopically, it is defined by
$\gamma_{\mathrm{th}} = V(\partial P/\partial E)_V = \alpha B_T V/C_V$, where
$\alpha$ is the volumetric thermal-expansion coefficient, $B_T$ the
isothermal bulk modulus, and $C_V$ the isochoric heat capacity;
microscopically, each phonon mode $(n,\mathbf{q})$ carries a mode
Gr\"uneisen parameter $\gamma_{n\mathbf{q}} = -\partial \ln
\omega_{n\mathbf{q}}/\partial \ln V$, and the thermodynamic value is
their heat-capacity-weighted average. Within the Mie--Gr\"uneisen
framework, $\gamma$ links the thermal energy to the thermal pressure
and is therefore the key ingredient in reducing shock Hugoniot data to
isotherms, in constructing wide-range EOS tables, and in predicting
thermal expansion. An error in $\gamma$ propagates directly into every
finite-temperature property derived from such models.

The standard first-principles route to $\gamma$ combines
density-functional theory (DFT) lattice dynamics---computed either by
the finite-displacement method~\cite{kresse1995ab, ackland1997practical}
or by density-functional perturbation theory~\cite{giannozzi1991ab,
gonze1997dynamical}---with the quasiharmonic approximation (QHA), in
which the phonon frequencies acquire a volume dependence but remain
independent of temperature at fixed volume. The QHA is computationally
efficient and is generally considered reliable well below the melting
temperature, particularly below the Debye temperature, where thermal
atomic displacements are small. For elemental fcc metals such as Al, Cu,
Ag, and Au, quasiharmonic calculations reproduce the measured thermal
properties very well~\cite{grabowski2007ab}. Among the bcc metals, the
calculated thermal expansion of Mo agrees with experiment up to about
1000~K~\cite{gong2024ab}.

Tantalum does not follow this pattern. Taioli et
al.~\cite{taioli2007melting} reported a quasiharmonic value of just
over 2.0 at room temperature, and Cohen and
G\"ulseren~\cite{cohen2001thermal} obtained 2.09 at 300~K with a
particle-in-a-cell model, about 25\% above the experimental value of
1.64~\cite{katahara1976pressure}. Cohen and G\"ulseren noted that the
origin of this discrepancy was unknown. The overestimate is present
already at room temperature, well below melting, where the QHA would
be expected to perform well.

The limits of the QHA have been analyzed recently. Starting from
self-consistent phonon theory, Masuki et
al.~\cite{masuki2022anharmonic} showed that the Gr\"uneisen formula
survives anharmonic renormalization provided the quasiharmonic
frequencies are replaced by their their counterparts renormalized by
phonon--phonon interactions, and that the error the QHA incurs in the
Gr\"uneisen parameter and the thermal-expansion coefficient is of
order $\langle \hat{U}_4 \rangle / \langle \hat{U}_2 \rangle$, the
ratio of the quartic to the harmonic contributions to the vibrational
potential energy. The QHA is therefore accurate for weakly anharmonic
materials, but its values of $\gamma$ and of the thermal expansion can
deviate appreciably when the anharmonicity is strong. The same work
shows that good agreement of the QHA with measured phonon frequency
shifts can result from a cancellation between two anharmonic
contributions and does not by itself validate the QHA values of
$\gamma$.

The physics that the QHA leaves out is the explicit temperature
dependence of the phonon frequencies produced by anharmonic
interactions, as distinct from the implicit temperature dependence
that enters only through thermal expansion. Anharmonic contributions
in the bcc refractory metals have been studied from first
principles~\cite{srinivasan2023anharmonicity}, and several
finite-temperature lattice-dynamics schemes have been developed to
capture them, including the self-consistent \textit{ab initio} lattice
dynamics (SCAILD) method, which showed that phonon--phonon
interactions stabilize the high-temperature bcc phases of Ti, Zr, and
Hf~\cite{souvatzis2008entropy}, the temperature-dependent effective
potential (TDEP) method~\cite{hellman2011lattice}, the statistical
moment method~\cite{masuda2003thermodynamic}, and the harmonic
ensemble lattice dynamics (HELD) approach~\cite{DelaRocha2024}
employed here, in which temperature-renormalized effective force
constants are extracted from ensembles of displacement--force data
generated at the temperature of interest.

The purpose of this work is not to introduce a new way of calculating the
Gr\"uneisen parameter, but to show that 0~K phonons are not adequate for
tantalum, and that the standard expressions give much better results when
they are evaluated with temperature-dependent phonons. HELD is driven by
\textit{ab initio} molecular dynamics (QMD) at 300~K, and the resulting
Gr\"uneisen parameter is compared with experiment and with published
calculations. As an independent check, we also evaluate the thermodynamic
Gr\"uneisen parameter from the pressure--energy slope in separate
QMD simulations at 300, 700, and 1900~K.
Finally, we isolate the role of the 0~K phonons with an
embedded-atom-model potential~\cite{ravelo2013shock} that was fitted to
the experimental Gr\"uneisen parameter. For this
potential, quasiharmonic, HELD, and molecular-dynamics (MD) results can be
compared for the same interatomic interactions, up to 2000~K.

Beyond tantalum, these results highlight limitations in the
reliability of QHA-based EOS models for bcc transition metals
generally, where soft transverse branches tied to the shear
instabilities of the bcc lattice are a common feature. They also apply
finite-temperature Gr"uneisen theory to an elemental metal, in
contrast to Ref.~\cite{masuki2022anharmonic}, where quantitative
validation of the anharmonic framework was restricted to insulators
(Si, diamond, NaCl, and MgO).

The remainder of this paper is organized as follows. In
Sec.~\ref{sec:methods}, we describe our computational methodology,
including the density-functional calculations, the harmonic ensemble
lattice dynamics (HELD) framework, the \textit{ab initio} and
classical molecular-dynamics simulations, and the definitions of the
Gr\"uneisen parameter used in this
work. Section~\ref{sec:results_and_discussion} presents our
first-principles results at 300~K and high temperatures, analyzes the
mode-resolved contributions to $\gamma$, and isolates the role of 0~K
phonons using the embedded-atom potential up to 2100~K.  We summarize
our main findings and their broader implications in
Sec.~\ref{sec:conclusion}.

\section{\label{sec:methods}Methods}

\subsection{\label{sec:dft}Density-functional calculations}

Density-functional theory (DFT) calculations used the
Quantum ESPRESSO package~\cite{QE2009, QE2017} and the
generalized gradient approximation (GGA) with the
Perdew--Burke--Ernzerhof (PBE) exchange-correlation
functional~\cite{perdew1996generalized} and a scalar-relativistic
ultrasoft pseudopotential (USPP) with 13 valence electrons
($5s^2\,5p^6\,5d^3\,6s^2$), so that the $5s$ and $5p$ semicore states are
treated as valence. The kinetic-energy cutoffs were 80~Ry for the
wave functions and 800~Ry for the charge density, and the
self-consistency loop was iterated until the total-energy change between
successive iterations fell below $10^{-7}$~Ry. Electronic
occupations were treated with Marzari--Vanderbilt (cold)
smearing~\cite{marzari1999thermal} with a width of 0.02~Ry.
The unit-cell calculations used a $7\times7\times7$ $k$-point mesh.

Zero-temperature calculations were used to determine the equilibrium
volume, to check the methodology against the measured phonon
dispersions, and to evaluate the Gr\"uneisen parameter with 0~K phonons.
The 0~K phonons were obtained with the finite-displacement
method as implemented in \textsc{Phonopy}~\cite{TOGO20151}, using a
$4\times4\times4$ supercell.
The static (cold-curve) equation of state was obtained by fitting
total energies computed over a range of volumes to a Birch--Murnaghan
form. The resulting equilibrium volume $V_0$, bulk modulus $B_0$, and
pressure derivative $B_0'$ are compared with experiment in
Table~\ref{table:1}.

\subsection{\label{sec:held}Harmonic ensemble lattice dynamics}

Finite-temperature phonon properties were computed with the harmonic
ensemble lattice dynamics (HELD) method~\cite{DelaRocha2024}, using
our own implementation~\cite{diaz2024lattice} of a harmonic
temperature-dependent effective-potential
scheme~\cite{reyes2024thermally} in the spirit of the TDEP
method~\cite{hellman2011lattice}. The central idea is that, although
the model Hamiltonian is truncated at second order in the atomic
displacements, the force constants are not the second derivatives of
the potential at the equilibrium positions; instead, they are
\emph{effective}, temperature-dependent force constants obtained by
fitting the harmonic form to displacement--force data sets generated
at the temperature of interest. Anharmonicity thus enters through the
temperature dependence of the effective force constants.

The instantaneous position of atom $k$ in unit cell $l$ is written as
\begin{equation}
\mathbf{R}(k,l;t)=\mathbf{R}^{0}(k,l)+\mathbf{u}(k,l;t),
\end{equation}
where $\mathbf{u}$ is the displacement from the equilibrium position
$\mathbf{R}^{0}$. Displacement configurations consistent with the
canonical ensemble at temperature $T$ are generated by stochastically
sampling the normal modes~\cite{Grimvall1999},
\begin{equation}
\begin{split}
u_{\alpha}(k,l;t) = \frac{1}{(N_c M_k)^{1/2}}
\sum_{n,\mathbf{q}}\frac{[E(n,\mathbf{q})]^{1/2}}{\omega(n,\mathbf{q})}
\,\varepsilon_{\alpha}(n,\mathbf{q};k) \\
\times \exp\left\{ i[\mathbf{q}\cdot\mathbf{R}^0(k,l)
-\omega(n,\mathbf{q})\,t] \right\},
\end{split}\label{eq:qmd_disp}
\end{equation}
where $N_c$ is the number of primitive cells in the supercell, $M_k$
is the mass of atom $k$, $\varepsilon_{\alpha}(n,\mathbf{q};k)$ is the
$\alpha$ component of the polarization vector of mode
$(n,\mathbf{q})$, $\omega(n,\mathbf{q})$ is its eigenfrequency, and
the mode energy
\begin{equation}
E(n,\mathbf{q}) =
\left[\tfrac{1}{2} + n_B\!\left(\omega(n,\mathbf{q}),T\right)\right]
\hbar\,\omega(n,\mathbf{q}),
\end{equation}
with $n_B(\omega,T)=[e^{\hbar\omega/k_BT}-1]^{-1}$ the Bose--Einstein
occupation, includes the zero-point
contribution~\cite{reyes2024thermally}.
The mode amplitudes are drawn from a normal distribution scaled by the
thermal standard deviation of each mode, so that the ensemble samples
the thermal phase space of the lattice~\cite{Bussi2007, Grimvall1999}.

Given an ensemble of displacement--force data sets, from
either \textit{ab initio} or classical MD, the effective interatomic force
constants are obtained as the least-squares solution (pseudoinverse)
of the linear relation between forces and displacements, and the
dynamical matrix is constructed from them using the
Parlinski--Li--Kawazoe method for extended
supercells~\cite{parlinski1997first}. Phonon frequencies were computed
from the dynamical matrices with \textsc{Phonopy}~\cite{TOGO20151}.

\subsection{\label{sec:qmd}\textit{Ab initio} molecular dynamics (QMD)}

Two independent sets of \textit{ab initio} molecular-dynamics
simulations were performed: one to obtain the effective force constants
used by HELD, and one to evaluate the thermodynamic Gr\"uneisen
parameter directly. We refer to them as HELD-QMD and direct QMD,
respectively.

\textit{HELD-QMD.} The simulations that supply the forces for HELD
were carried out with Quantum ESPRESSO, using stochastic phase-space
sampling~\cite{Bussi2007, Grimvall1999} and the same pseudopotential,
functional, cutoffs, smearing, and self-consistency threshold as in
the 0~K calculations. We used a $4\times4\times4$ supercell of the
conventional bcc cell (128 atoms), with Brillouin-zone sampling
restricted to the $\Gamma$ point, as is common in QMD simulations of
cells of this size~\cite{reyes2024thermally}. The thermalization
follows the procedure of Refs.~\cite{diaz2024lattice,
  reyes2024thermally, Bussi2007}. The 128-atom cells were first
relaxed to minimize the energy and then thermalized at 300~K with
classical MD, and the resulting atomic positions were used as starting
configurations for the QMD runs. The target temperature was maintained
with the stochastic velocity-rescaling (SVR)
thermostat~\cite{Bussi2007} in the canonical (NVT) ensemble, and
equilibration was verified by following the temperature as a function
of time step in constant-energy (NVE) runs.  The QMD simulations used
a time step of 1~fs and were carried out in two stages. The forces
from the first stage were used to compute an initial set of effective
force constants, from which the displacements
[Eq.~(\ref{eq:qmd_disp})] for the second stage were generated. The
final force constants were evaluated from the last steps of the
trajectories, after thermalization.  These runs serve only to sample
atomic positions and forces at the target temperature: the phonon
dispersions are obtained from the fitted force constants, not from the
time evolution of the trajectories.  Calculations were performed at
three volumes: the zero-pressure volume and volumes 1\% smaller and
1\% larger, $V_{\pm}=V_0(1\pm0.01)$. All three started from the same
initial atomic configuration.

\textit{Direct QMD.} The simulations used to evaluate the
thermodynamic Gr\"uneisen parameter were carried out with the Vienna
\textit{Ab initio} Simulation Package (VASP)~\cite{kresse1993ab,
  kresse1994ab, kresse1996efficiency, kresse1996efficient}. The
electron--ion interaction was described with the
projector-augmented-wave (PAW) method~\cite{blochl1994projector,
  kresse1999ultrasoft}, using a Ta potential with the $5p$ electrons
treated as valence, and exchange and correlation with the
Perdew--Wang~91 GGA functional~\cite{perdew1992atoms}. The simulation
cells contained 54 atoms ($3\times3\times3$ conventional cells), and
Brillouin-zone sampling was restricted to the $\Gamma$ point. We used
a plane-wave cutoff of 400~eV, Gaussian smearing with a width of
0.1~eV, and an electronic convergence threshold of $10^{-4}$~eV. The
simulations were run at constant volume and temperature (NVT) with a
time step of 1~fs, using velocity rescaling to control the
temperature. The Gr\"uneisen parameter was evaluated at 300, 700, and
1900~K at volumes corresponding to near-zero pressure
(Table~\ref{table:3}). These volumes were located by heating the cell
slowly at a few fixed volumes and interpolating to zero pressure.  At
each volume, $(\partial P/\partial E)_V$ was estimated by a finite
difference between simulations at temperatures approximately 200~K
above and below the target temperature. The ionic kinetic
contributions are included in $P$ and $E$.

\subsection{\label{sec:md}Classical molecular dynamics}

To test the use of 0~K phonons for a fixed interatomic potential, and
to extend the study to higher temperatures (300--2100~K, below the
melting point of tantalum), HELD was also driven by classical
molecular-dynamics simulations performed with
\textsc{LAMMPS}~\cite{plimpton1995fast, thompson2022lammps}, using the
embedded-atom-model (EAM) potential of Ravelo et
al.~\cite{ravelo2013shock}. The HELD, MD, and QHA calculations with
this potential used $5\times5\times5$ supercells of the conventional
bcc cell (250 atoms) in the NVT ensemble with a Nos\'e--Hoover
thermostat. Each HELD run covered 1~ns with a time step of 5~fs
(200{,}000 steps). Atomic positions, velocities, and forces were
recorded every 200 steps, giving 1000 snapshots from which effective
force constants were calculated. One hundred force-constant sets
selected at random were averaged to produce the dispersion relations,
and the resulting dynamical matrix was diagonalized at approximately
16{,}000 $q$~points in the Brillouin zone.

The thermodynamic Gr\"uneisen parameter of the EAM model was obtained
from direct MD simulations. At each temperature, the
HELD, QHA, and MD calculations were performed at the same
zero-pressure volume.

\subsection{\label{sec:defs}Definitions of the Gr\"uneisen parameter}

Three definitions of the Gr\"uneisen parameter are used in this work.
The \emph{thermodynamic} Gr\"uneisen parameter is
\begin{equation}\label{eq:mdgp}
\gamma_{\mathrm{th}} = V\left(\frac{\partial P}{\partial E}\right)_V
= \frac{V}{C_V}\left(\frac{\partial P}{\partial T}\right)_V
= \frac{\alpha B_T V}{C_V},
\end{equation}
where $E$ is the internal energy, $P$ the pressure, $\alpha$ the
volumetric thermal-expansion coefficient, $B_T$ the isothermal bulk
modulus, and $C_V$ the isochoric heat capacity. It was evaluated from
direct molecular dynamics, both \textit{ab initio} and classical, by
finite differences at constant volume, varying the temperature above and
below the target temperature.

The \emph{mode} Gr\"uneisen parameter
$\gamma_{n\mathbf{q}} = -\partial\ln\omega_{n\mathbf{q}}/\partial\ln V$
is evaluated by central finite differences between the volumes $V_{-}$
and $V_{+}$ defined above,
\begin{equation}\label{eq:my_gp}
\gamma_{n\mathbf{q}} =
\frac{\bar{V}}{\bar{\omega}}\,
\frac{\Delta\omega}{\Delta V},
\end{equation}
where $\Delta\omega=\omega(V_{-})-\omega(V_{+})$, $\Delta
V=V_{+}-V_{-}>0$, $\bar{V}=(V_{+}+V_{-})/2$, and
$\bar{\omega}=[\omega(V_{+})+\omega(V_{-})]/2$. With this definition,
$\Delta\omega$ is the frequency change of a given mode upon
compression at fixed temperature and has the same sign as
$\gamma_{n\mathbf{q}}$: $\Delta\omega>0$ for a mode that stiffens
under compression, and $\Delta\omega<0$ for a mode with a negative
Gr\"uneisen parameter.

We label the acoustic branches TA2, TA1, and LA, where TA2 is the lower
and TA1 the upper transverse branch along $\Gamma$--N, and LA is the
longitudinal branch. Because \textsc{Phonopy} returns the frequencies at
each $q$~point in ascending order, the ordering does not follow the
branches through mode crossings. The modes were therefore tracked
manually along the high-symmetry directions, so that $\Delta\omega$ is
always evaluated between corresponding modes and the TA2, TA1, and LA
labels are preserved through each crossing.

The \emph{vibrational} (average) Gr\"uneisen parameter is the
heat-capacity-weighted average of the mode values,
\begin{equation}\label{eq:qhagp}
\gamma_{\mathrm{vib}}(V,T)=
\frac{\sum_{n,\mathbf{q}} \gamma_{n\mathbf{q}}\,
C_{n\mathbf{q}}(V,T)}
{\sum_{n,\mathbf{q}} C_{n\mathbf{q}}(V,T)},
\end{equation}
where the mode heat capacity is
\begin{equation}
C_{n\mathbf{q}}(V,T)= k_B
\left(\frac{\hbar\omega_{n\mathbf{q}}}{k_BT}\right)^2
\frac{e^{\hbar\omega_{n\mathbf{q}}/k_BT}}
{\left(e^{\hbar\omega_{n\mathbf{q}}/k_BT}-1\right)^2}.
\end{equation}
The weighting matters below the maximum phonon temperature
$T_{\mathrm{max}} = \hbar\omega_{\mathrm{max}}/k_B$, where low-frequency modes are
preferentially populated. In the classical limit $T \gg T_{\mathrm{max}}$, each
$C_{n\mathbf{q}}\to k_B$ and $\gamma_{\mathrm{vib}}$ reduces to the unweighted
average $\langle\gamma_{n\mathbf{q}}\rangle$ over all modes. For
tantalum, $\omega_{\mathrm{max}}/2\pi\approx5$~THz, so $T_{\mathrm{max}}\approx 240$~K; at
300~K the mode heat capacities are already within about 5\% of $k_B$ and
the average is nearly unweighted. In the QHA the frequencies entering
Eqs.~(\ref{eq:my_gp}) and (\ref{eq:qhagp}) depend on volume only; in HELD
they carry, in addition, an explicit temperature dependence through the
effective force constants.

\section{\label{sec:results_and_discussion}Results and Discussion}

\subsection{\label{sec:abinitio}First-principles results}

\begin{table}[tb]
\centering
\begin{tabular}{lccc}
 \toprule
 & $V_0$ (\AA$^3$/atom) & $B_0$ (GPa) & $B_0'$ \\
 \midrule
 DFT (0~K) & 18.264 & 193.2 & 3.32 \\
 Expt. & 18.049 & 194.7 & 3.40 \\
 \bottomrule
\end{tabular}
\caption{Calculated (0~K DFT) and experimental~\cite{cynn1999equation}
equilibrium volume $V_0$, bulk modulus $B_0$, and pressure derivative
$B_0'$ of tantalum.}
\label{table:1}
\end{table}

The static equation of state obtained from the Birch--Murnaghan fit is
summarized in Table~\ref{table:1}. The equilibrium volume, bulk modulus,
and pressure derivative agree well with the diamond-anvil-cell
measurements of Cynn and Yoo~\cite{cynn1999equation}, with differences of
1.2\%, 0.8\%, and 2.4\%, respectively.

\begin{figure}[tb]
\includegraphics[width=\figwidth]{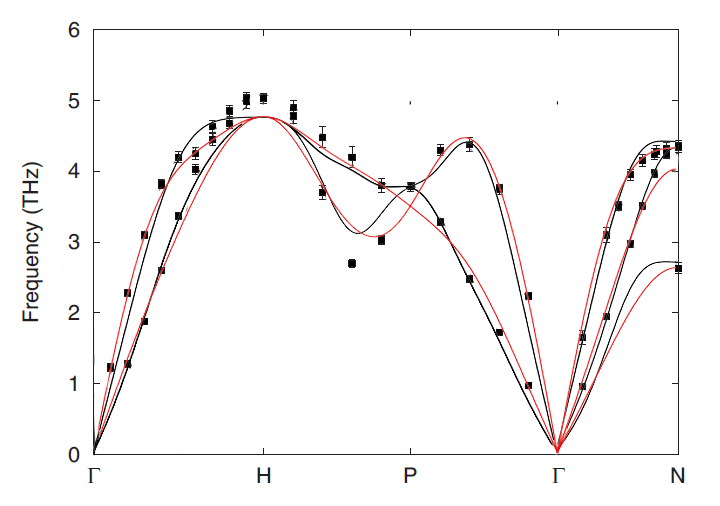}
\caption{\label{fig:dispersion1}
Phonon dispersions of tantalum at the zero-pressure volume from 0~K
DFT (black lines) and from HELD-QMD at 300~K (red lines). Solid squares
are the inelastic-neutron-scattering data of
Ref.~\cite{woods1964lattice}, with error bars indicating the measurement
uncertainties. Along $\Gamma$--N the branches are, in order of increasing
frequency, TA2, TA1, and LA.}
\end{figure}

Figure~\ref{fig:dispersion1} compares the phonon dispersions along the
high-symmetry directions, computed from 0~K DFT and 300~K HELD-QMD,
against the inelastic-neutron-scattering data of
Woods~\cite{woods1964lattice}. Both calculations reproduce the
measured dispersions well. Such agreement is often taken as evidence
that 0~K phonons also give a good description of the thermal
properties. For tantalum this does not follow. Taioli et
al.~\cite{taioli2007melting} also found almost perfect agreement with
the measured dispersions, but their Gr\"uneisen parameter is just over
2.0. The Gr\"uneisen parameter depends on how the phonon frequencies
change with volume, and not on the frequencies themselves. As shown
below, the two sets of phonons give very different Gr\"uneisen
parameters, even though both agree with the measured dispersions.

\begin{table}[tb]
\centering
\begin{tabular}{llc}
 \toprule
 Source & Method & $\gamma$ \\
 \midrule
 This work & HELD-QMD, $\gamma_{\mathrm{vib}}$ & 1.71 \\
 This work & Direct QMD, $\gamma_{\mathrm{th}}$ & $1.49\pm0.08$ \\
 This work & QHA (0~K phonons) & 2.29 \\
 Experiment~\cite{katahara1976pressure} & & 1.64 \\
 Taioli et al.~\cite{taioli2007melting} & QHA & $\gtrsim2.0$ \\
 Cohen and G\"ulseren~\cite{cohen2001thermal} & Cell model & 2.09 \\
 Liu et al.~\cite{liu2009ab} & QHA & 1.75 \\
 \bottomrule
\end{tabular}
\caption{Gr\"uneisen parameter of tantalum at 300~K and zero pressure.}
\label{table:2}
\end{table}

\begin{table}[tb]
\centering
\begin{tabular}{ccc}
 \toprule
  $T$ (K) & $V$ (\AA$^3$/atom) & $\gamma_{\mathrm{th}}$ \\
 \midrule
 300 & 18.74 & $1.49\pm0.08$ \\
 700 & 18.97 & $1.52\pm0.07$ \\
 1900 & 19.36 & $1.60\pm0.10$ \\
 \bottomrule
\end{tabular}
\caption{Thermodynamic Gr\"uneisen parameter
$\gamma_{\mathrm{th}}=V(\partial P/\partial E)_V$ from direct QMD simulations
near zero pressure.}
\label{table:3}
\end{table}

\begin{figure}[tb]
\includegraphics[width=\figwidth]{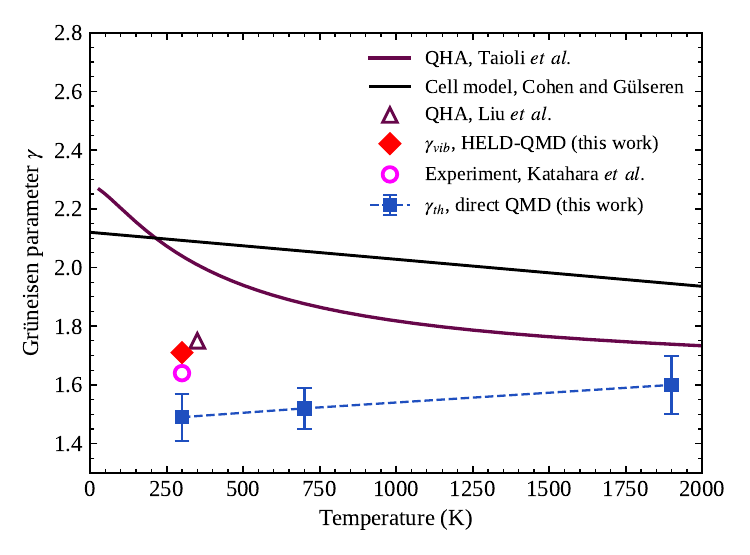}
\caption{\label{fig:gp1}
Gr\"uneisen parameter of tantalum at zero pressure as a function of
temperature. Red diamond: vibrational value from HELD-QMD at 300~K; blue
squares: thermodynamic value from direct QMD (Table~\ref{table:3}; the
dashed line is a guide to the eye). Open circle:
experiment~\cite{katahara1976pressure}. Maroon line: QHA calculation of
Ref.~\cite{taioli2007melting}; black line: cell-model calculation of
Ref.~\cite{cohen2001thermal}; open triangle: QHA value of
Ref.~\cite{liu2009ab} at 300~K, offset horizontally for clarity.}
\end{figure}

Table~\ref{table:2} and Fig.~\ref{fig:gp1} compare the calculated
Gr\"uneisen parameters with experiment and with published
first-principles results. At 300~K, HELD-QMD gives
$\gamma_{\mathrm{vib}}=1.71$, within 5\% of the experimental value of
1.64~\cite{katahara1976pressure}. The direct QMD simulations, which do
not rely on a phonon picture, give $\gamma_{\mathrm{th}}=1.49\pm0.08$,
about 9\% below experiment. The two finite-temperature evaluations
bracket the measured value, although they use different
exchange-correlation functionals, pseudopotentials, cell sizes, and
definitions of $\gamma$.  In contrast, when the 0~K phonons are used
with the same functional and pseudopotential, we obtain
$\gamma_{\mathrm{vib}}=2.29$, about 40\% above experiment, although
the Brillouin-zone sampling differs between the two calculations. The
quasiharmonic value of Taioli et al.~\cite{taioli2007melting} and the
cell-model value of Cohen and G\"ulseren~\cite{cohen2001thermal} are
also well above experiment. Liu et al.~\cite{liu2009ab} obtained 1.75.

The difference between the direct QMD and quasiharmonic results is
largest at low temperature. At 300~K, the value of Taioli et
al.~\cite{taioli2007melting} is higher by more than 0.5, whereas at
1900~K the difference is about 0.14, comparable to the
uncertainty. The direct QMD value itself changes little with
temperature: the increase from 1.49 at 300~K to 1.60 at 1900~K is
within the combined uncertainties (Table~\ref{table:3}).

\begin{figure}[tb]
\includegraphics[width=\figwidth]{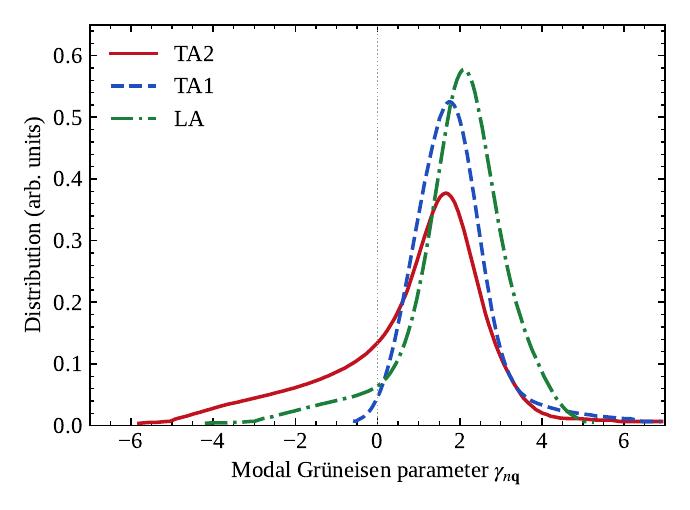}
\caption{\label{fig:gp_hist} Distributions of the mode Gr\"uneisen
  parameters [Eq.~(\ref{eq:my_gp})] at 300~K from HELD-QMD, evaluated
  at approximately 16{,}000 $q$~points in the Brillouin zone, for the
  lower transverse (TA2), upper transverse (TA1), and longitudinal
  (LA) branches.}
\end{figure}

Figure~\ref{fig:gp_hist} shows how the individual modes contribute to the
average at 300~K. The branch averages are 1.31 for TA2, 1.93 for TA1, and
1.89 for LA. The three distributions
peak at similar values, near $\gamma\approx2$, but they differ in shape.
TA1 is almost entirely positive, and LA has a weak negative tail. TA2 has
a long negative tail that extends to $\gamma\approx-6$ and contains about
a quarter of the modes. This tail makes the TA2 average the lowest of the
three and reduces $\gamma_{\mathrm{vib}}$.

\begin{figure}[tb]
\includegraphics[width=\figwidth]{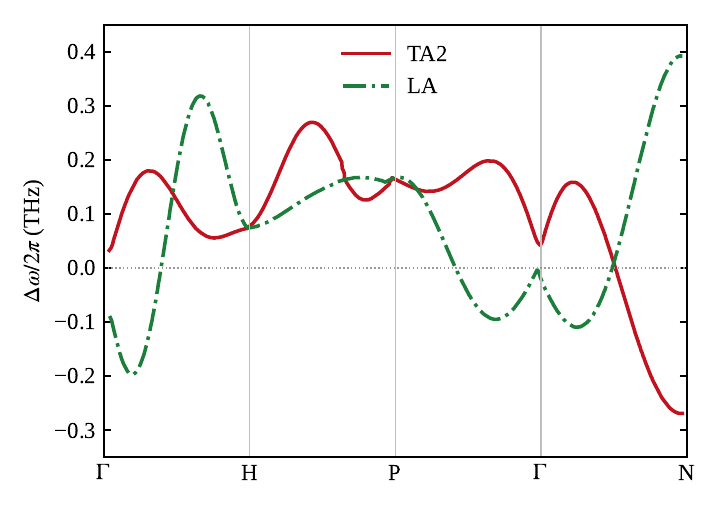}
\caption{\label{fig:dw}
Frequency change $\Delta\omega=\omega(V_{-})-\omega(V_{+})$ between
volumes 1\% below and 1\% above the zero-pressure volume, along the
high-symmetry directions, at 300~K from HELD-QMD, for the lower
transverse (TA2) and longitudinal (LA) branches. Positive values
correspond to positive mode Gr\"uneisen parameters.}
\end{figure}

Figure~\ref{fig:dw} locates the negative TA2 modes in the Brillouin zone.
Along $\Gamma$--N, $\Delta\omega$ for this branch changes sign about
halfway and reaches $-0.27$~THz at N, which corresponds to a mode
Gr\"uneisen parameter of about $-5$. The frequency of this mode therefore
increases with increasing volume. The LA branch is positive at H, P, and
N and negative at smaller wave vectors.

\subsection{\label{sec:hight}Test of 0~K phonons with a classical potential}

\begin{figure}[tb]
\includegraphics[width=\figwidth]{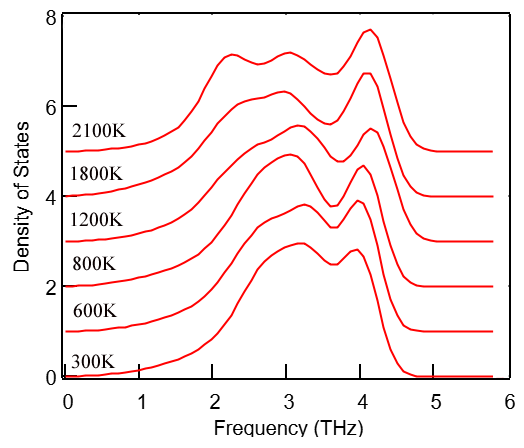}
\caption{\label{fig:dos}
Phonon density of states of tantalum from HELD driven by classical
molecular dynamics with the EAM potential~\cite{ravelo2013shock}, for
temperatures from 300 to 2100~K. Curves are offset vertically for
clarity.}
\end{figure}

The EAM potential~\cite{ravelo2013shock} allows a direct test of the
use of 0~K phonons, because the quasiharmonic, HELD, and MD values can
be compared for the same interactions. It also extends the study to
higher temperatures, from 300 to 2100~K. Figure~\ref{fig:dos} shows
the resulting phonon density of states. The low-frequency part of the
spectrum, dominated by the transverse branches, softens strongly with
increasing temperature, and by 2100~K a separate peak has developed
near 2.3~THz, which we associate with the lower transverse branch
(TA2). The high-frequency longitudinal peak near 4~THz shows no
softening and moves to slightly higher frequency.

\begin{figure}[tb]
\includegraphics[width=\figwidth]{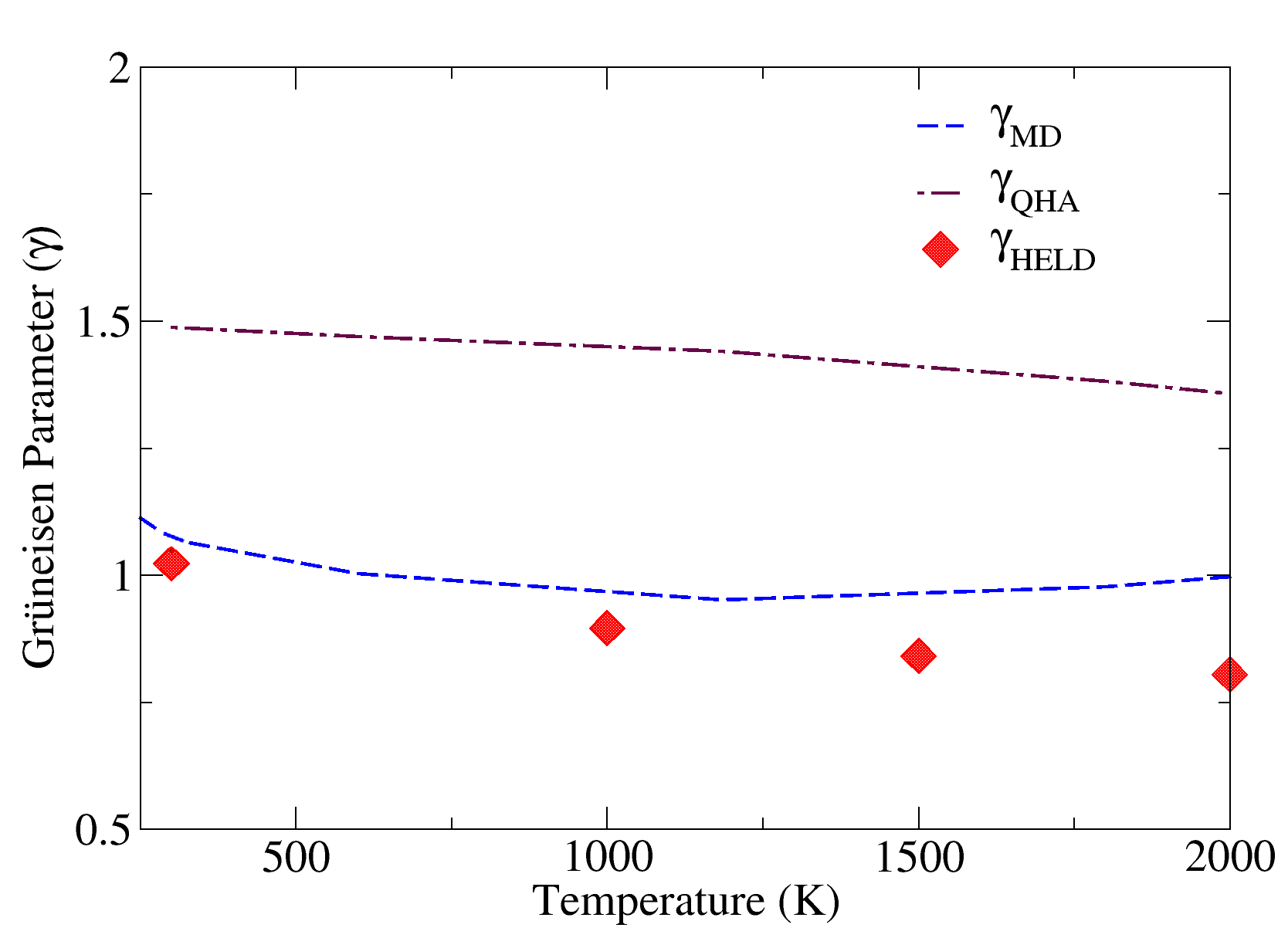}
\caption{\label{fig:gp2}
Gr\"uneisen parameter of tantalum as a function of temperature at zero
pressure, computed with the EAM potential~\cite{ravelo2013shock}. Maroon
dash-dotted line: vibrational Gr\"uneisen parameter from the QHA; blue
dashed line: thermodynamic Gr\"uneisen parameter from molecular dynamics
[Eq.~(\ref{eq:mdgp})]; red diamonds: vibrational Gr\"uneisen parameter
from HELD.}
\end{figure}

Figure~\ref{fig:gp2} compares three Gr\"uneisen parameters computed
with the same EAM potential: the thermodynamic $\gamma_{\mathrm{th}}$ from
direct molecular dynamics [Eq.~(\ref{eq:mdgp})], and $\gamma_{\mathrm{vib}}$
[Eq.~(\ref{eq:qhagp})] evaluated with HELD and with quasiharmonic
frequencies. Details of the MD and QHA calculations are given in
Refs.~\cite{bimal2019quasi, kc2024thermal}.

The potential was explicitly fitted to the experimental Gr\"uneisen
parameter at 300~K using lattice dynamics with 0~K phonons. The QHA
value of 1.49 at 300~K is therefore close to experiment by
construction.  The Gr\"uneisen parameter obtained from the derivative
of the thermal pressure with respect to temperature
[Eq.~(\ref{eq:mdgp})] using this EAM potential gives a value of 1.07,
about 30\% lower. When the 0~K phonons are replaced by the 300~K
phonons, HELD gives a value of 1.02, within 5\% of the MD value. The
interatomic interactions are identical in the three calculations, so
the difference comes from the use of 0~K phonons.At higher
temperatures, the HELD value continues to decrease, reaching 0.80 at
2000~K, while the molecular-dynamics value levels off near 1.0, so
that the two differ by about 20\% at 2000~K. HELD therefore captures
the leading anharmonic effect at and moderately above room
temperature, but not the full anharmonicity at high temperatures.

\section{\label{sec:conclusion}Conclusion}

We have shown that 0~K phonons are not adequate for calculating the
Gr\"uneisen parameter of tantalum, and that including the explicit
temperature dependence of the phonon spectrum brings first-principles
predictions much closer to experiment. Using effective force constants
from \textit{ab initio} molecular dynamics at 300~K within HELD, we
obtained a vibrational Gr\"uneisen parameter of $\gamma_{\mathrm{vib}}
= 1.71$, within 5\% of the experimental value of 1.64, whereas all 0~K
quasiharmonic calculations we compared overestimate $\gamma$ at room
temperature. From independent direct \textit{ab initio}
molecular-dynamics simulations, we found $\gamma_{\mathrm{th}} =
1.49\pm0.08$ at 300~K with little temperature variation up to 1900~K
($1.60\pm0.10$), showing that the discrepancy with the QHA is largest
at low temperature. We trace this reduction to negative mode
Gr\"uneisen parameters along the lower transverse branch (TA2) near the
N point (reaching about $-5$), which arise from the explicit
temperature dependence of the force constants.

Using an embedded-atom potential, we isolated the origin of the
discrepancy and examined the limits of both the QHA and HELD. For
identical interatomic interactions at 300~K, a potential fitted to the
experimental value via 0~K lattice dynamics gave 1.49 in the QHA but
1.07 in direct molecular dynamics; when we replaced the 0~K phonons
with 300~K phonons, we obtained 1.02 in HELD, removing most of the
difference. Beyond confirming that 0~K phonons are the source of the
error, our results show that fitting interatomic potentials to thermal
properties through 0~K lattice dynamics does not ensure accurate
finite-temperature dynamics. Extending this comparison to 2000~K, we
found that HELD drops to 0.80 while molecular dynamics levels off near
1.0, indicating that effective harmonic force constants capture the
leading anharmonicity near room temperature but not all higher-order
anharmonic effects at high temperatures.

More broadly, our findings extend the anharmonic Gr\"uneisen framework
of Masuki et al.~\cite{masuki2022anharmonic}---whose
quantitative tests were limited to insulators---to an elemental metal,
and directly apply to QHA-based equations of state and thermal-property
models across the bcc transition metals. In contrast to group-VI bcc
metals such as Mo, where 0~K quasiharmonic phonons reproduce measured
thermal properties well over a wide temperature
range~\cite{gong2024ab}, group-V refractory metals exhibit markedly
different anharmonic behavior~\cite{srinivasan2023anharmonicity}.
Because V and Nb share the soft transverse acoustic branches of Ta,
they are natural candidates to show a similar breakdown of 0~K phonons
in evaluating $\gamma$. Related anharmonic phonon renormalization is
likewise central to the dynamically stabilized high-temperature bcc
phases of group-IV metals (Ti, Zr, and
Hf)~\cite{souvatzis2008entropy}. Unlike fcc metals and weakly
anharmonic bcc metals such as Mo, we have shown that tantalum requires
temperature-dependent phonons for accurate evaluation of thermal properties.

\begin{acknowledgments}
This research used resources of the National Energy Research Scientific
Computing Center (NERSC), a U.S. Department of Energy Office of Science
User Facility located at Lawrence Berkeley National Laboratory, operated
under Contract No.~DE-AC02-05CH11231 using NERSC award BES-ERCAP18664.
Part of this work was supported by Los Alamos National Laboratory under U.S.
Department of Energy Contract No.~89233218CNA000001.
\end{acknowledgments}

\section*{Data Availability}
The data that support the findings of this article are not publicly
available. Requests for further information or data should be sent to the authors.

\bibliography{tantalum_preprint}

\end{document}